\documentclass[prl,twocolumn,superscriptaddress,amsmath,amssymb,floatfix]{revtex4-2}
\usepackage{graphicx}
\usepackage{bm}
\usepackage[colorlinks=true,linkcolor=blue,citecolor=blue,urlcolor=blue]{hyperref}

\begin{document}

\title{Thermodynamics of a Turbulent Engine}

\author{Amilcare Porporato}
\email{aporpora@princeton.edu}
\affiliation{Department of Civil and Environmental Engineering and High Meadows Environmental Institute, Princeton University, Princeton, New Jersey 08544, USA}
\author{Andrew D. Bragg}
\affiliation{Department of Civil and Environmental Engineering, Duke University, Durham, North Carolina 27708, USA}
\author{Gabriel G. Katul}
\affiliation{Department of Civil, Construction and Environmental Engineering, The University of Alabama, Tuscaloosa, Alabama, USA}

\date{\today}

\begin{abstract}
Turbulent flows can act as a thermodynamic reservoir for suspended particles, enabling the construction of a turbulent engine. Heavy particles with small Stokes numbers in a stirred tank obey a barometric distribution with an effective temperature set by the turbulent diffusivity and the particle drag coefficient. Slow changes in stirring generate transformations between nonequilibrium steady states, in which the suspended sediment exchanges turbulence heat and performs work against gravity and on a confining mesh. A cycle between two stirring intensities is a turbulent engine whose efficiency is bounded by the corresponding effective temperatures. The turbulent bath requires a continuous housekeeping power to maintain it, which makes its nonequilibrium character explicit.
\end{abstract}

\maketitle

\emph{Introduction.}---Thermodynamics and turbulence have been linked since Joule's experiment~\cite{Joule1850}. Between mechanical work and molecular internal energy, however, energy is stored as turbulent kinetic energy (TKE), whose macroscopic fluctuations lie outside the usual scope of classical thermodynamics. Their random character has nonetheless long invited thermodynamic interpretations, from the eddy thermodynamics of Richardson and Blackadar~\cite{Richardson1920,Blackadar1955} and Onsager's statistical mechanics of two-dimensional vortices~\cite{Eyink2006} to recent thermodynamic descriptions of the turbulent cascade~\cite{Porporato2020,Yao2026}, which have also motivated several effective temperatures~\cite{Porporato2020,Yao2026,Castaing1996}. For a credible extended thermodynamics of turbulence, however, the crucial question is whether turbulence can act as a genuine reservoir: one whose temperature is registered by a system in contact with it, with which energy is exchanged partly as heat and partly as work, and whose disordered fluctuations can therefore be rectified into useful work, much as thermal agitation is in a heat engine.

\begin{figure*}[t]
\includegraphics[width=0.85\textwidth]{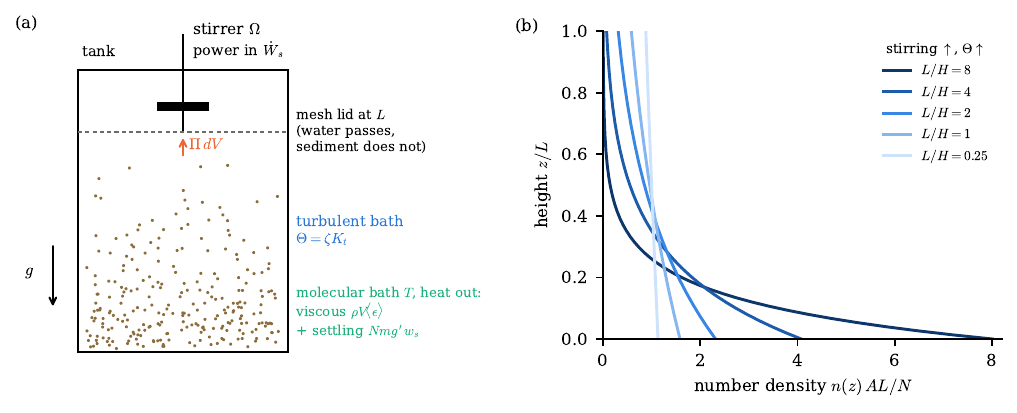}
\caption{(a) Turbulent Joule experiment. A stirrer injects power $\dot W_s$, which leaves continuously as heat to the molecular bath at temperature $T$, through viscous dissipation and settling drag, Eq.~(\ref{eq:budget}). Suspended sediment equilibrates with the turbulence at temperature $\Theta=\zeta K_t$. A mesh lid at height $L$, permeable to water but not to sediment, allows work $\Pi\,dV$. (b) Steady number-density profiles, Eq.~(\ref{eq:baro}); stronger stirring lowers $L/H$.}
\label{fig:setup}
\end{figure*}

Here we propose such a construction: a version of Joule's experiment in which the water carries a dilute suspension of small heavy particles (Fig.~\ref{fig:setup}). At each stirring rate the system reaches a nonequilibrium steady state, sustained by the continuous flow of power through turbulence to molecular heat, and slow changes in stirring connect sequences of such states. We show that the suspended particles obey the thermodynamics of an ideal gas in a gravitational field, with turbulence acting as their heat bath, an analogy already introduced for bedload entrainment~\cite{hunt1999}. The suspension thereby provides a thermometer for turbulence, distinguishes heat from work in exchanges with it, and, when cycled between stirring rates, realizes a turbulent heat engine.

\emph{Barometric law.}---Consider particles of mass $m$, density $\rho_p$ and drag coefficient $\zeta$ in a fluid of density $\rho$ and kinematic viscosity $\nu$. Buoyancy enters only through the reduced gravity $g'=(1-\rho/\rho_p)\,g$, and the particles settle at the terminal velocity $w_s=mg'/\zeta$. In homogeneous turbulence the particle eddy diffusivity is $K_t=\nu_t/Sc_t$, with $\nu_t\gg\nu$ the eddy viscosity and the turbulent Schmidt number $Sc_t$ set to unity, a plausible assumption when particle inertia is small. With $K_t$ independent of height $z$, the zero-flux steady state of the mean number concentration $n(z)$ satisfies $K_t\,dn/dz=-w_s n$, so that
\begin{equation}
n(z)\propto e^{-z/H},\qquad H=\frac{K_t}{w_s}.
\label{eq:baro}
\end{equation}
This is the Rouse profile of sediment transport in its homogeneous limit~\cite{Rouse1937}, identical to the barometric distribution $n\propto e^{-mg'z/\Theta}$ with
\begin{equation}
\Theta=mg'H=\zeta K_t,
\label{eq:Theta}
\end{equation}
the Einstein relation~\cite{Einstein1905} with the molecular diffusivity $D=k_BT/\zeta$ replaced by $K_t$ ($k_B$ Boltzmann's constant, $T$ the absolute temperature). The particles thus see the turbulence as a heat bath at temperature $\Theta$, as colloids see the solvent in Perrin's experiment~\cite{Perrin1909}. For fine sand ($d\approx100\,\mu$m, $w_s\approx1$ cm/s) in a tank stirred to $K_t\sim10^{-3}$ m$^2$/s, $H\sim10^{-1}$ m and $\Theta\sim10^{11}k_BT$. The sediment works as a thermometer because its weight converts $\Theta$ into a measurable length, $H=\Theta/mg'$, comparable to the tank height $L$ when $w_sL/K_t\sim1$. The grains must also follow the flow and remain suspended, which requires a small micro-scale Stokes number, $St=\tau_p/\tau_K\ll1$, and $w_s/\sigma_w\ll1$, where $\tau_p$ is the particle response time, $\tau_K=(\nu/\langle\epsilon\rangle)^{1/2}$ the Kolmogorov time, $\sigma_w$ the root-mean-square vertical velocity and $\langle\epsilon\rangle$ the mean dissipation rate of TKE in the water volume $V_w$. The suspension is assumed dilute enough not to alter the turbulence, and the Reynolds number large enough for inhomogeneities to be confined to thin boundary layers at the walls. Homogeneous turbulence with negligible mean flow can be produced by random jet arrays or oscillating grids~\cite{Variano2008,Hopfinger1976}.

\emph{Energy throughflow and the turbulent thermostat.}---At steady state, the stirring power is dissipated as heat to the molecular bath at temperature $T$ as
\begin{equation}
\dot W_s=\rho V_w\langle\epsilon\rangle+P_{\rm hk},\qquad P_{\rm hk}=Nmg'\,w_s ,
\label{eq:budget}
\end{equation}
where $N$ is the number of suspended grains and $P_{\rm hk}$ is Bagnold's suspension work~\cite{Bagnold1966}, dissipated by drag as every particle slips downward relative to the fluid at speed $w_s$ while the turbulent flux lifts it back on average. For a dilute suspension it is a small fraction of $\dot W_s$.

The link to the turbulent cascade follows from the Lagrangian second-order structure function of the vertical velocity at time lag $\tau'$: $D_{ww}=C_0\langle\epsilon\rangle\tau'$ in the inertial subrange, $\tau_K\ll\tau'\ll T_L$, with $T_L$ the Lagrangian integral time and $C_0$ the Lagrangian Kolmogorov constant~\cite{Sawford1991}, and $D_{ww}=2\sigma_w^2$ for $\tau'\gg T_L$. Matching at $\tau'\approx T_L$ gives $T_L\approx2\sigma_w^2/(C_0\langle\epsilon\rangle)$. With Taylor's theory, $K_t=\sigma_w^2T_L$~\cite{Taylor1922}, this defines a diffusive length $\ell=K_t/\sigma_w=\sigma_wT_L\ll L$ and a Reynolds number $Re_\ell=\sigma_w\ell/\nu$, with $\sigma_w=(C_0\ell\langle\epsilon\rangle/2)^{1/3}$. Since $\langle\epsilon\rangle\approx\dot W_s/(\rho V_w)$, Eq.~(\ref{eq:Theta}) gives, at high $Re_\ell$,
\begin{equation}
\Theta\simeq\zeta\Big(\frac{C_0}{2}\Big)^{1/3}\ell^{4/3}\Big(\frac{\dot W_s}{\rho V_w}\Big)^{1/3}:
\label{eq:thermostat}
\end{equation}
the stirrer acts as a thermostat, and the temperature of the bath grows as the cube root of the power that maintains it. Including molecular diffusion, $\Theta=\zeta(D+K_t)=k_BT\,(1+Sc_p\,Re_\ell)$, with $Sc_p=\nu/D$ the molecular Schmidt number of the particles: $Re_\ell$ interpolates between the molecular bath at rest, $\Theta=k_BT$, and the turbulent bath, with raising $Re_\ell$ corresponding to heating.

With isotropy, $\sigma_w^2=2k/3$ in terms of the TKE per unit mass $k$, and the particle response time $\tau_p=m/\zeta$ (added mass neglected), Eq.~(\ref{eq:Theta}) becomes
\begin{equation}
\Theta=m\sigma_w^2\,\frac{T_L}{\tau_p}:
\label{eq:Taylor}
\end{equation}
the diffusive temperature is the kinetic, equipartition-type temperature $m\sigma_w^2$ amplified by the inverse Lagrangian macro-scale Stokes number. The kinetic choice underlies Castaing's temperature and its recent use, $T=2k_\ell/\gamma_t$ with $k_\ell$ the subscale kinetic energy and $\gamma_t$ fitted to data~\cite{Castaing1996,Yao2026}. Unlike thermal noise, which the fluctuation--dissipation theorem ties to the friction $\zeta$, turbulent forcing has memory, $T_L\gg\tau_p$, and is independent of $\zeta$, so the diffusive temperature exceeds the kinetic one by $T_L/\tau_p\sim10^2$--$10^3$, an instance of the observable dependence of effective temperatures out of equilibrium~\cite{Cugliandolo1997}. Since turbulence imposes a diffusivity rather than an energy, $\Theta$ depends on the probe through $\zeta$, but ratios do not: $\Theta_c/\Theta_h=K_{t,c}/K_{t,h}$ for any sediment that follows the flow. Cycle efficiencies, and hence an absolute temperature scale in Kelvin's sense, are thus independent of the thermometer, as in the ideal-gas thermometer.

\emph{Fundamental relations.}---Locally, at height $z$, the suspended particles form an ideal solution of number density $n(z)$, with the configurational entropy per unit volume of indistinguishable particles $s=n\,[1-\ln(n\lambda^3)]$, where $\lambda$ is an arbitrary reference length (entropy is dimensionless and $\Theta$ has units of energy). The local Gibbs relation $\Theta\,ds=-\mu_{\rm in}\,dn$ defines the intrinsic chemical potential $\mu_{\rm in}=\Theta\ln(n\lambda^3)$, and the Euler relation $\Theta s=p-\mu_{\rm in}n$ gives the partial pressure $p=n\Theta$, the turbulent analogue of van 't Hoff's osmotic pressure.

\begin{figure*}[t]
\includegraphics[width=\textwidth]{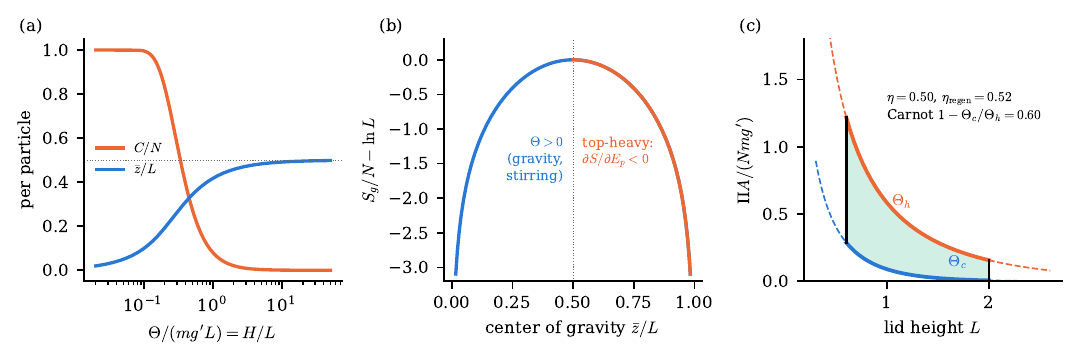}
\caption{(a) Heat capacity per particle, Eq.~(\ref{eq:C}), and center of gravity, Eq.~(\ref{eq:eos}), versus $\Theta/(mg'L)=H/L$; full mixing gives $\bar z=L/2$ and $C=0$. (b) Configurational entropy versus center of gravity in a bounded column; states with $\bar z>L/2$ (orange) would have negative temperature if the field energy were counted as internal energy. (c) Stirling cycle between two stirring rates, $\Theta_h=1$ and $\Theta_c=0.4$ (units of $mg'$ times the length unit), with lid heights $0.6$ and $2$: work $W=0.55$ per particle, efficiency $\eta=0.50$ ($0.52$ with an ideal regenerator) against the Carnot value $0.60$. Dashed: isotherms.}
\label{fig:thermo}
\end{figure*}

For a column of cross section $A$ and height $L$, bounded above by a mesh permeable to water but not to sediment, the particle number is $N=A\!\int_0^L n\,dz$, the volume $V=AL$, the center of gravity $X=A\!\int_0^L zn\,dz=N\bar z$ and the entropy $S=A\!\int_0^L s\,dz$. Maximizing $S$ at fixed $N$, $X$ and $V$ gives a uniform total chemical potential, $\mu_{\rm in}(z)+mg'z=\mu$, which is the barometric profile~(\ref{eq:baro}) with $mg'/\Theta$ the Lagrange multiplier of $X$. Following Ref.~\cite{Calabrese2019}, the field energy thus enters the chemical potential and not the internal energy. Had it been counted as internal energy, the temperature $(\partial S/\partial E_p)^{-1}$, with $E_p=mg'X$, would become negative for top-heavy profiles [Fig.~\ref{fig:thermo}(b)], readily produced with buoyant particles ($g'<0$), as in other bounded-energy systems~\cite{Braun2013}; here $\Theta$ stays positive and the sign change is carried by the field. By Gibbs--Duhem, $dp=n\,d\mu_{\rm in}$, uniform $\mu$ is equivalent to hydrostatic balance of the sediment pressure, $dp/dz=-n\,mg'$, which with $p=\zeta K_t n$ and $mg'=\zeta w_s$ is the zero-flux condition behind Eq.~(\ref{eq:baro}): the turbulent flux acts as the gradient of an osmotic pressure, as in Einstein's derivation~\cite{Einstein1905}.

Varying the profile and the lid height, using uniform $\mu$ in the interior and the local Euler relation at $z=L$, gives
\begin{equation}
\Theta\,dS=dU+mg'\,dX+\Pi\,dV-\mu\,dN ,
\label{eq:gibbs}
\end{equation}
in which the field $mg'$ is intensive with $X$ its extensive conjugate, $\Pi=n(L)\,\Theta$ is the sediment pressure on the mesh, and the particle internal energy $U$ does not depend on $X$ or $V$. The turbulent temperature is thus the inverse slope of the entropy against the center of gravity, $1/\Theta=(\partial S/\partial X)_{V,N}/mg'$, with its value imposed by the bath through Eq.~(\ref{eq:Theta}). We call $\Theta\,dS$ \emph{turbulence heat}, to distinguish it from the heat $Q_T$ released to the molecular bath: it is heat with respect to the turbulent reservoir, which exists only through the power $\dot W_s$. At fixed $N$ the turbulence heat goes entirely into work against the field and on the mesh. With $x=L/H$, the normalized profile $n(z)=N\,e^{-z/H}/[AH(1-e^{-x})]$ gives the equations of state
\begin{align}
\frac{\bar z}{L}&=\frac1x-\frac{1}{e^x-1},\qquad \Pi=\frac{Nmg'}{A}\,\frac{1}{e^x-1},\label{eq:eos}\\
\frac{S}{N}&=\ln\!\Big[\frac{AH}{N\lambda^3}\big(1-e^{-x}\big)\Big]+2-\frac{x}{e^x-1},\label{eq:S}
\end{align}
and $\mu=\Theta\ln[N\lambda^3/(AH(1-e^{-x}))]$; the factor $N$ in Eq.~(\ref{eq:S}), from indistinguishability, is required for the $\mu\,dN$ term.

\emph{Quasi-static turbulence transformations.}---These change the stirring rate or the lid position slowly compared with the relaxation times of the bath and of the sediment, $T_L$ and the time to re-establish the profile, of order $L^2/K_t$ or $L/w_s$. Each intermediate state is then a nonequilibrium steady state (NESS) characterized by $\Theta$, $V$ and $N$, and the energy exchanged by the sediment splits~\cite{Oono1998} into a housekeeping part, $P_{\rm hk}$ integrated over the transformation, which maintains the steady state and ends as heat at $T$, and an excess part, which obeys Eq.~(\ref{eq:gibbs}). The tank's energy balance reads $d(E_K+E_p)/dt=\dot W_s-\dot Q_T-\Pi\,\dot V$, with $E_K$ the turbulent kinetic energy: over a transformation, $\Delta E_p+\int\Pi\,dV$ is the turbulence heat drawn from the bath (the excess heat of steady-state thermodynamics), and $\Delta E_K$ the change in energy stored in the bath itself. Increasing $\dot W_s$ at fixed lid raises $\Theta$: the sediment spreads, its entropy grows and its center of gravity rises [Fig.~\ref{fig:thermo}(a)], the turbulence heat $\Theta\,dS$ being converted entirely into work against gravity, $mg'\,dX$, as in the isothermal expansion of an ideal gas. The heat capacity at fixed field and volume,
\begin{equation}
\frac{C}{N}=\frac{\Theta}{N}\Big(\frac{\partial S}{\partial\Theta}\Big)_{g',V}=1-\frac{x^2e^x}{(e^x-1)^2},
\label{eq:C}
\end{equation}
equals one when the sediment is confined near the bottom and vanishes at full mixing, where $\bar z\to L/2$ and no more energy can be stored [Fig.~\ref{fig:thermo}(a)]. This Schottky-like saturation, a consequence of the bounded column, is a direct experimental signature.

\emph{A turbulent engine.}---Since the sediment exchanges turbulence heat with a reservoir whose temperature is set by the stirring rate, Eq.~(\ref{eq:thermostat}), it can run a cycle between two stirring rates, using the mesh lid as a piston that lifts a weight. Figure~\ref{fig:thermo}(c) shows a Stirling cycle: isothermal expansion at $\Theta_h$, cooling at fixed lid, isothermal compression at $\Theta_c$, heating at fixed lid. Its efficiency relative to the turbulence heat drawn from the hot bath is $0.50$, below the Carnot bound $1-\Theta_c/\Theta_h=0.60$ because the heat capacity depends on the volume. The relevant costs, however, are the throughflows of Eq.~(\ref{eq:budget}). A quasi-static cycle must be slow compared with the settling time $H/w_s$, so over a cycle of duration $\tau$ the ratio between the net work, of order $N\Theta=Nmg'H$, and the housekeeping energy $Nmg'w_s\tau$ is of order $H/(w_s\tau)\ll1$; relative to the total stirring energy $\dot W_s\tau$ it is smaller still, by the factor $P_{\rm hk}/\dot W_s$. The engine converts a tiny fraction of the stirring power into work, but through a genuine cycle between two turbulent baths, the turbulent counterpart of colloidal and active-bath heat engines~\cite{Blickle2012,Krishnamurthy2016}.

\emph{Discussion and conclusions.}---The turbulent bath supplies the ingredients of classical thermodynamics, but at the cost of a housekeeping power. Turbulence is in this sense a dissipative structure~\cite{Nicolis1977}, whose onset creates the hot reservoir and which, unlike an equilibrium reservoir, depends on how it is maintained: on the forcing, the geometry and the particles it carries.

The idealized engine above is best viewed as a thought experiment, whose finite-time realization is far from trivial. Homogeneous turbulence makes $K_t$, and hence $\Theta$, independent of height; where $\sigma_w^2$ varies, turbophoresis adds a drift toward weaker turbulence~\cite{Reeks1983} and the sediment becomes a nonisothermal atmosphere. Particle inertia alters the effective settling velocity, increasing it through preferential sweeping at $\tau_p/\tau_K\sim0.1$--$1$~\cite{Wang1993}, or reducing it through loitering in updrafts and through Basset-history and added-mass forces~\cite{Li2023}. At moderate $Re_\ell$ the Lagrangian constant $C_0$ has not yet reached its asymptotic value, $C_0\approx6$~\cite{Ou2006,Lien2002}, which adds a weak Reynolds-number dependence to Eq.~(\ref{eq:thermostat}). These effects break the barometric law in measurable ways and so delimit the regime in which the sediment is an ideal turbulent thermometer. Even where no analytical model is available, however, sediment lifted by turbulence can in principle still act as the working substance of a turbulent engine. Finally, the force on a permeable lid would be masked by turbulent stresses on the mesh; a contactless alternative is a magnetic field acting on ferromagnetic particles, which adds a tunable field to gravity, so that work is done by changing the intensive variable at fixed volume.

Within these limits, a stirred suspension turns the long-standing analogy between turbulence and heat into an operational thermodynamics: turbulence acts as a reservoir with a measurable temperature, exchanges heat and work with a system in contact with it, and drives a cycle that rectifies its fluctuations into work, at a housekeeping cost that marks it as a nonequilibrium engine. The same construction may serve as a route to an extended thermodynamics of turbulence wherever suspended particles or scalars can probe turbulent baths.

\begin{acknowledgments} We thank Charles Meneveau for useful discussions. \end{acknowledgments}


\begin{thebibliography}{99}
\bibitem{Joule1850} J. P. Joule, Phil. Trans. R. Soc. Lond. \textbf{140}, 61 (1850).
\bibitem{Richardson1920} L. F. Richardson, Proc. R. Soc. Lond. A \textbf{97}, 354 (1920).
\bibitem{Blackadar1955} A. K. Blackadar, J. Meteorol. \textbf{12}, 165 (1955).
\bibitem{Eyink2006} G. L. Eyink and K. R. Sreenivasan, Rev. Mod. Phys. \textbf{78}, 87 (2006).
\bibitem{Porporato2020} A. Porporato, M. Hooshyar, A. D. Bragg, and G. Katul, Proc. R. Soc. A \textbf{476}, 20200468 (2020).
\bibitem{Yao2026} H. Yao, T. Zaki, and C. Meneveau, Phil. Trans. R. Soc. A \textbf{384}, 20250030 (2026).
\bibitem{Castaing1996} B. Castaing, J. Phys. II \textbf{6}, 105 (1996).
\bibitem{hunt1999} A. G. Hunt, J. Geophys. Res. \textbf{104}, 15409 (1999).
\bibitem{Rouse1937} H. Rouse, Trans. Am. Soc. Civ. Eng. \textbf{102}, 463 (1937).
\bibitem{Einstein1905} A. Einstein, Ann. Phys. (Leipzig) \textbf{17}, 549 (1905).
\bibitem{Perrin1909} J. Perrin, Ann. Chim. Phys. \textbf{18}, 5 (1909).
\bibitem{Variano2008} E. A. Variano and E. A. Cowen, J. Fluid Mech. \textbf{604}, 1 (2008).
\bibitem{Hopfinger1976} E. J. Hopfinger and J.-A. Toly, J. Fluid Mech. \textbf{78}, 155 (1976).
\bibitem{Bagnold1966} R. A. Bagnold, U.S. Geol. Surv. Prof. Pap. 422-I (1966).
\bibitem{Sawford1991} B. L. Sawford, Phys. Fluids A \textbf{3}, 1577 (1991).
\bibitem{Taylor1922} G. I. Taylor, Proc. London Math. Soc. \textbf{s2-20}, 196 (1922).
\bibitem{Cugliandolo1997} L. F. Cugliandolo, J. Kurchan, and L. Peliti, Phys. Rev. E \textbf{55}, 3898 (1997).
\bibitem{Calabrese2019} S. Calabrese and A. Porporato, Phys. Lett. A \textbf{383}, 2153 (2019).
\bibitem{Braun2013} S. Braun, J. P. Ronzheimer, M. Schreiber, S. S. Hodgman, T. Rom, I. Bloch, and U. Schneider, Science \textbf{339}, 52 (2013).
\bibitem{Oono1998} Y. Oono and M. Paniconi, Prog. Theor. Phys. Suppl. \textbf{130}, 29 (1998).
\bibitem{Blickle2012} V. Blickle and C. Bechinger, Nat. Phys. \textbf{8}, 143 (2012).
\bibitem{Krishnamurthy2016} S. Krishnamurthy, S. Ghosh, D. Chatterji, R. Ganapathy, and A. K. Sood, Nat. Phys. \textbf{12}, 1134 (2016).
\bibitem{Nicolis1977} G. Nicolis and I. Prigogine, \textit{Self-Organization in Nonequilibrium Systems} (Wiley, New York, 1977).
\bibitem{Reeks1983} M. W. Reeks, J. Aerosol Sci. \textbf{14}, 729 (1983).
\bibitem{Wang1993} L.-P. Wang and M. R. Maxey, J. Fluid Mech. \textbf{256}, 27 (1993).
\bibitem{Li2023} S. Li, A. D. Bragg, and G. G. Katul, Geophys. Res. Lett. \textbf{50}, e2023GL105810 (2023).
\bibitem{Ou2006} N. T. Ouellette, H. Xu, M. Bourgoin, and E. Bodenschatz, New J. Phys. \textbf{8}, 102 (2006).
\bibitem{Lien2002} R.-C. Lien and E. A. D'Asaro, Phys. Fluids \textbf{14}, 4456 (2002).
\end{thebibliography}
\end{document}